\documentclass[conference]{IEEEtran}
\IEEEoverridecommandlockouts
\usepackage{cite}
\usepackage{amsmath,amssymb,amsfonts}
\usepackage{algorithmic}
\usepackage{graphicx}
\usepackage{textcomp}
\usepackage{xcolor}
\usepackage{eso-pic}
\newif\ifarxiv
\arxivtrue
\def\BibTeX{{\rm B\kern-.05em{\sc i\kern-.025em b}\kern-.08em
    T\kern-.1667em\lower.7ex\hbox{E}\kern-.125emX}}
\begin{document}
\bstctlcite{IEEEexample:BSTcontrol}
\ifarxiv
\AddToShipoutPictureFG*{%
  \AtPageLowerLeft{%
    \put(\LenToUnit{0.5\paperwidth},\LenToUnit{9mm}){%
      \makebox[0pt][c]{\parbox[b]{\textwidth}{\centering\footnotesize
        This work has been submitted to the IEEE for possible publication. \\ Copyright may be transferred without notice, after which this version may no longer be accessible.}}}}}
\fi

\title{Single-Camera Gait Monitoring After Botulinum Toxin in Hereditary Spastic Paraplegia\\
\thanks{\textsuperscript{1}Hertie Institute for Clinical Brain Research (HIH), University of Tübingen, Germany.

\textsuperscript{2}Center for Integrative Neuroscience, University of Tübingen, Germany.

\textsuperscript{3}Center for Bionic Intelligence Tübingen Stuttgart (BITS), Germany.

\textsuperscript{4}Shirley Ryan AbilityLab, Chicago, USA.

\textsuperscript{5}Northwestern University, Chicago, USA.

Parts of this project were funded by "Stiftung für Hirnforschung am HIH".

We thank Katrin Dillmann-Jehn for her help with patient recruitment.
}
}

\author{Antonio Gogeascoechea$^{1,2}$, Julius Rominger$^{1,2}$, Luca Dürkop$^{1,2}$, Johanna Roller$^{1}$, Ludger Schöls$^{1}$,\\ R. James Cotton$^{4,5}$, Winfried Ilg$^{1,2,3}$, and Daniel Häufle$^{1,2,3}$}

\maketitle

\begin{abstract}
Hereditary spastic paraplegia (HSP) progresses slowly, and monitoring progression or treatments such as botulinum toxin requires repeated gait assessments that marker-based motion capture makes costly. We asked whether one video camera can detect the post-treatment gait changes captured by markers. Three people with HSP walked with synchronised markers, surface EMG and a single camera before and after botulinum toxin treatment (five treatment cycles; one person treated three times). We fitted a biomechanical model to the video and compared its joint angles, spatiotemporal parameters and post-treatment changes against marker-based kinematics of the same model. After constant-offset removal, root-mean-square angle errors were 2.7 [2.1--5.6]\textdegree{} at the hip, 3.5 [2.3--6.8]\textdegree{} at the knee and 3.8 [3.0--4.2]\textdegree{} at the ankle (median [range] across cycles).
Across walking speed, stride time, step length and stance duration, video detected 93\,\% of marker-detected changes, including 100\,\% in stride time and stance duration.
Across the joint-angle parameters, video detected 50\,\% of marker-detected changes and matched their sign in 65\,\%.
Physics-based imitation policies run on the fits did not reduce angle errors; muscle-policy activations correlated with distal EMG within sessions ($r$ = 0.53--0.73) but were no closer to post-treatment EMG shifts than zero change. Single-camera video can thus track spatiotemporal gait changes in HSP at routine clinic visits, whereas resolving joint-angle changes requires larger effects or multi-trial averaging.
\end{abstract}

\section{Introduction}
\label{sec:intro}

Hereditary spastic paraplegias (HSPs) are inherited neurodegenerative disorders causing progressive lower-limb spasticity, with impaired gait as their hallmark \cite{shribman_hereditary_2019,loris_mobile_2023}. Lacking disease-modifying therapies, trials require standardised outcomes \cite{siow_outcome_2023}: alongside the Spastic Paraplegia Rating Scale \cite{schule_spastic_2006}, instrumented gait analysis is among the most promising biomarkers to monitor progression and treatment \cite{siow_outcome_2023,klebe_gait_2004}. Marker-based motion capture quantifies gait changes after botulinum toxin in HSP \cite{lassmann_quantifying_2024} but is confined to specialised laboratories. Wearable inertial sensors bring gait analysis to clinics, capturing HSP progression \cite{regensburger_inertial_2022,loris_mobile_2023} and botulinum toxin effects \cite{ibrahim_mobile_2024}, yet need body-worn hardware and thus are time-consuming.

Video pose estimation needs only a camera and nothing on the body, while also providing joint kinematics. Monocular video recovers spatiotemporal parameters
in healthy adults with small errors \cite{stenum_two-dimensional_2021},
yields reliable gait-event timing across clinical populations \cite{cotton_transforming_2022}, and tracks speed modulation after stroke and in Parkinson's disease \cite{stenum_clinical_2024}. Joint angles are harder: reviews judge markerless angles insufficient for clinical use \cite{wade_applications_2022}, errors grow in simulated pathological gait \cite{horsak_concurrent_2023}, and inaccuracy is largest at the ankle \cite{stenum_two-dimensional_2021,horsak_validity_2025}.

Fitting a biomechanical model to keypoints enforces anatomical joint axes and constant segment lengths \cite{cotton_optimizing_2023,peiffer_portable_2026}.
From a handheld smartphone, the Portable Biomechanics Laboratory reached median angle errors near 3\textdegree{} (5\textdegree{} at the ankle), including in neurological injury against multi-camera markerless capture \cite{peiffer_portable_2026}. Closest to HSP, 2D video in children with spastic paraparesis agreed well with marker-based capture for sagittal range of motion \cite{molteni_comparing_2025}. Two monitoring questions remain open. First, with 3--5\textdegree{} errors, is monocular video sensitive enough to resolve the subtle, few-degree changes expected after focal interventions such as botulinum toxin injections? Smartphone video has followed post-intervention gait \cite{peiffer_portable_2026} but its sensitivity to treatment changes has not been validated against markers. Second, kinematic-only fits omit dynamics and muscle coordination, whereas corticospinal tract degeneration in HSP impairs descending control \cite{shribman_hereditary_2019}, so both disease and focal treatments act on muscles.

Botulinum toxin targets specific spastic muscles, yet surface EMG again requires a laboratory.
Physics-based imitation policies promise muscle-level estimates from video alone by driving a musculoskeletal model to track fitted kinematics, predicting joint torques and muscle activations without force plates or EMG.
KinTwin, trained on markerless capture of mostly movement-impaired individuals, provides torque- and muscle-driven policies but showed activations only qualitatively \cite{cotton_kintwin_2025}. A comparable policy correlated with EMG in nine unimpaired walkers \cite{simos_kinesis_2025} but used motion capture rather than video and was untested in impaired gait or across sessions.

\begin{figure*}[!t]
\centering
\includegraphics[width=\textwidth]{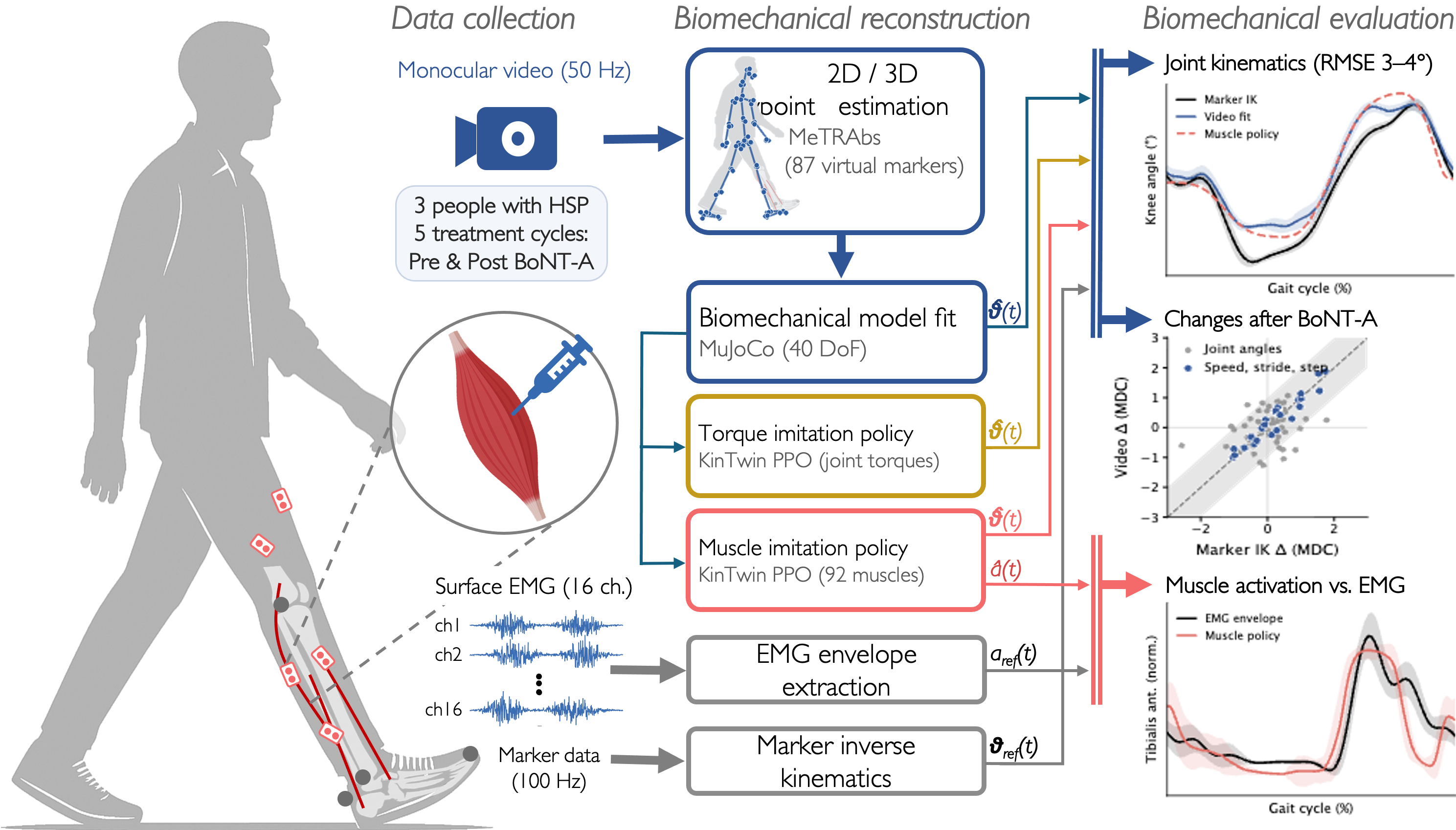}
\caption{Study overview. \emph{Data collection} (left): three people with HSP walked with markers, surface EMG and one calibrated RGB camera before and after botulinum toxin~A (BoNT-A). \emph{Biomechanical reconstruction} (middle): video keypoints drive a biomechanical fit (blue), tracked by KinTwin torque (gold) and muscle (coral) policies; markers drive inverse kinematics of the same model, and EMG is enveloped (grey). \emph{Biomechanical evaluation} (right): knee angle (top), post-treatment changes in units of marker minimal detectable change (MDC; middle), and tibialis anterior activation vs.\ EMG (bottom).}
\label{fig:overview}
\end{figure*}

To our knowledge, no study in HSP has validated monocular video against markers for post-treatment gait changes or compared video-driven muscle activations against EMG. Here, people with HSP walked with synchronised markers, surface EMG and one camera before and after botulinum toxin treatment (Fig.~\ref{fig:overview}). For reference agreement and post-treatment change, we evaluate: (i) spatiotemporal parameters (walking speed, stride time, step length and stance duration), (ii) sagittal joint angles from the video fit and KinTwin policies against marker inverse kinematics (IK), and (iii) muscle-policy activations against EMG. Tracking marker-detected changes from video could turn routine clinic visits into longitudinal monitoring of treatment response and progression.

\section{Methods}
\label{sec:methods}

\begin{figure*}[!t]
\centering
\includegraphics[width=0.94\textwidth]{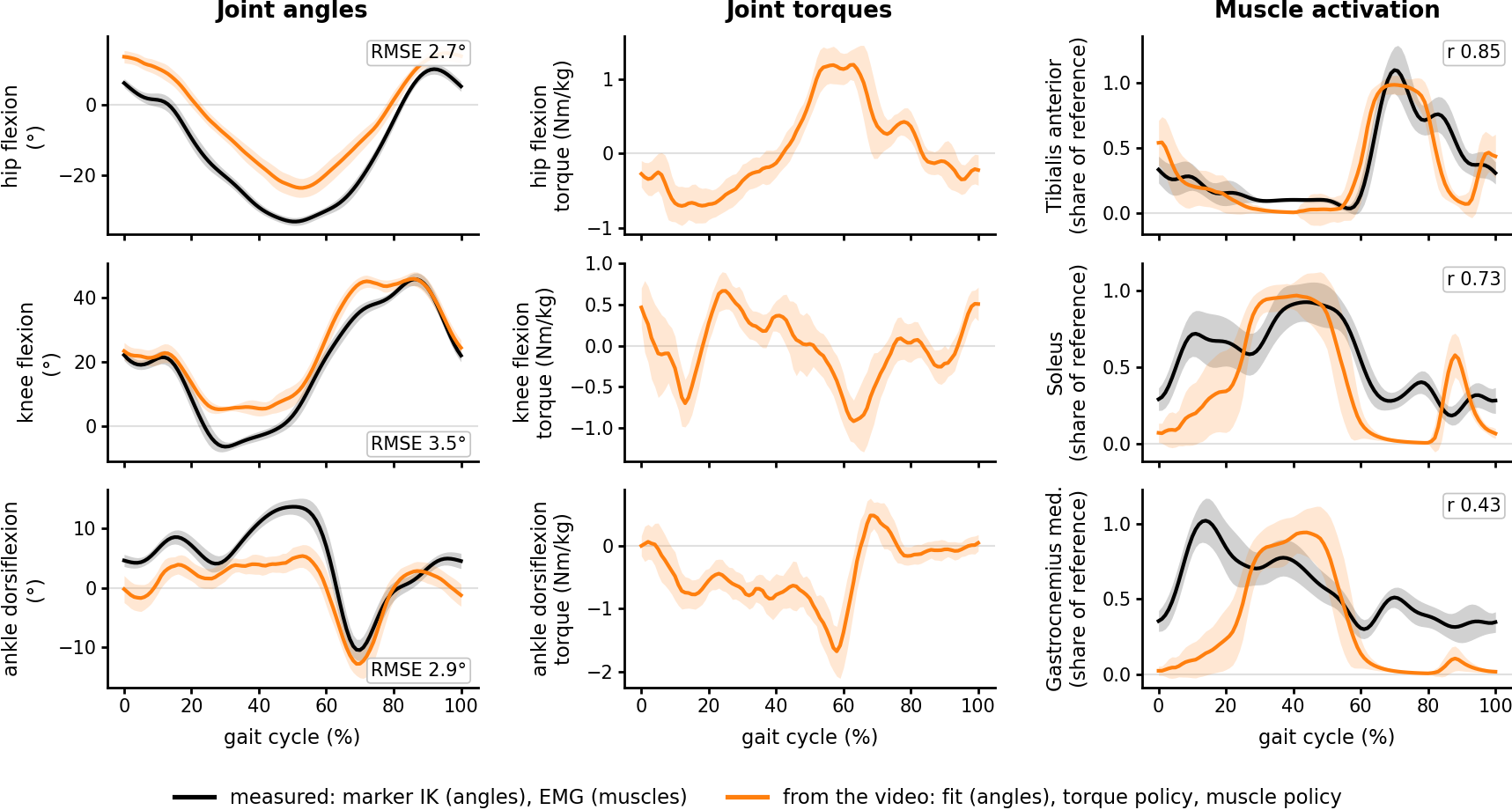}
\vspace{-1ex}
\caption{Representative example of resulting joint angles (left), torques (middle) and muscle activations (right) for one leg and session (cycle A1, pre-injection session, left leg), mean $\pm$ 1~SD over the normalised gait cycle. Black = measured, orange = from the video. RMSE = root mean square error after offset removal, r = correlation between mean curves. There is no reference torque.}
\label{fig:unified}
\vspace{-1ex}
\end{figure*}

\begin{figure}[!ht]
\centering
\includegraphics[width=\columnwidth]{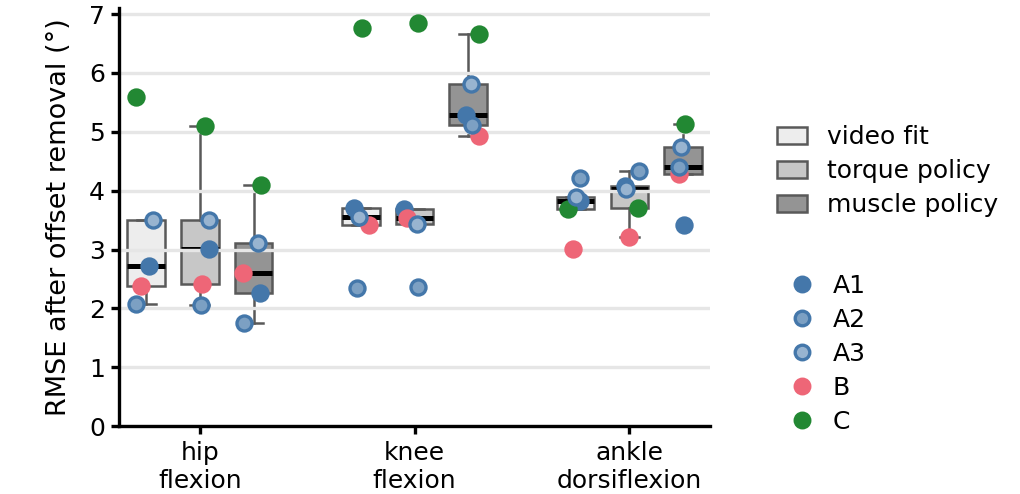}
\vspace{-1ex}
\caption{Offset-removed RMSE of the video fit and KinTwin policies vs.\ marker IK. Points: cycle medians over sessions and legs (colour = person); boxes: median and quartiles over the five treatment cycles.}
\label{fig:rmse}
\vspace{-1ex}
\end{figure}

\begin{figure*}[!t]
\centering
\includegraphics[width=0.95\textwidth]{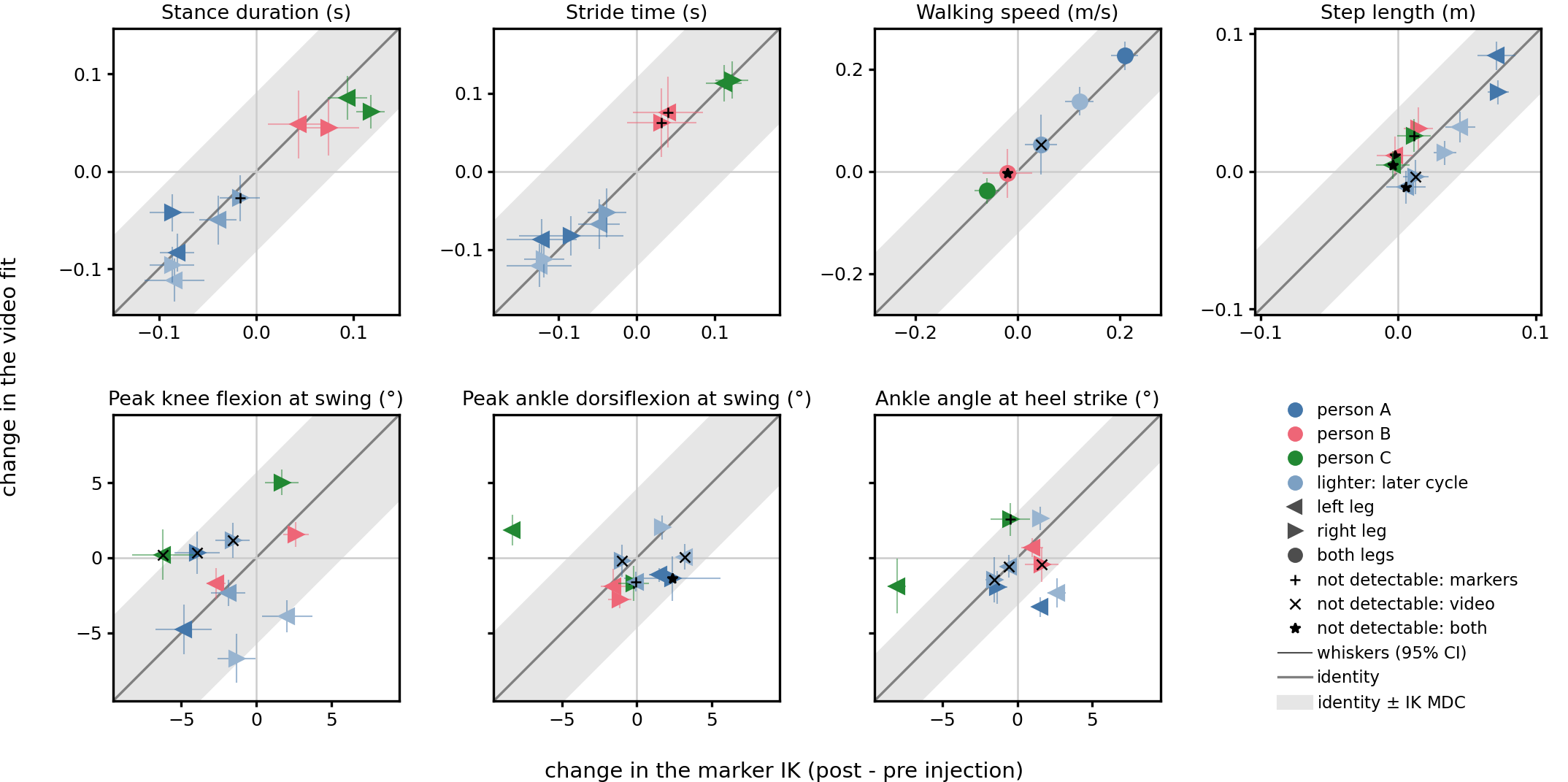}
\vspace{-1ex}
\caption{Post-treatment change in video fit vs.\ marker IK per cycle and leg ($\blacktriangleleft$/$\blacktriangleright$ = left/right leg; $\bullet$ = speed; colour = person, lighter = later cycle) with 95\,\% CIs. Black overlays mark non-detectable changes: $+$ marker IK, $\times$ video, $\bigstar$ both. Line and band: identity $\pm$ one-trial marker-IK MDC.}
\label{fig:prepost}
\vspace{-1ex}
\end{figure*}

\subsection{Participants and Protocol}
We analysed five treatment cycles of three people with HSP (A, B and C) who came to the gait laboratory of the University Hospital Tübingen before and 2 weeks after treatment with botulinum toxin A (BoNT-A). Person A completed three cycles (A1--A3, 3 and 6 months apart), and B and C one each. Calf and selected thigh muscles of both legs were injected in every cycle (Table~\ref{tab:bont}). After a T-pose calibration trial, participants walked 10\,m for up to 20 self-selected speed trials and 3--5 fast-speed trials. The University of Tübingen ethics committee approved the study 266/2017BO2. The participants gave their written informed consent.

\subsection{Reference Measurements}
Markers (41-marker Plug-in-Gait) were recorded at 100\,Hz with a 14-camera Vicon Vero v2.2 system (Nexus 2.18), labelled and gap-filled. Synchronised wireless surface EMG (Myon m320RX, 1000\,Hz, 16 channels) was recorded bilaterally from gluteus maximus, rectus femoris, adductor magnus, tibialis anterior, soleus, and medial and lateral gastrocnemii, plus right vastus medialis and semimembranosus, using SENIAM guidelines \cite{hermens_development_2000} without maximal voluntary contractions. Signals were band-pass filtered (20--400\,Hz), rectified and low-pass filtered (6\,Hz) with fourth-order zero-phase Butterworth filters. To standardise joint definitions across systems, we fitted the same MuJoCo model used for video reconstruction (Section~\ref{sec:video_fit}) to the 3D pelvis, lateral knee, malleolus, heel and metatarsal markers via inverse kinematics (marker IK). Body scales and marker offsets were calibrated on the T-pose by regularised least squares. The higher-residual session of each cycle inherited the other session's scale and standing pose so marker re-placement shifted offsets rather than joint angles. Heel strikes and toe-offs were detected from heel and toe trajectories \cite{zeni_two_2008}.

\begin{table}[!t]
\caption{BoNT-A Dose Injected per Muscle (IU)}
\label{tab:bont}
\centering
\scriptsize
\setlength{\tabcolsep}{4pt}
\begin{tabular}{lcccccc}
\hline
Cycle & Add. & Vastus m. & Gastr.\ m. & Gastr.\ l. & Tib.\ post. & Sol.\\
\hline
A1 & 100 & -- & 80/100 & 80/100 & -- & 100\\
A2 & 100 & -- & 100 & 100 & -- & 100\\
A3 & 100 & -- & 100 & 100 & -- & 100\\
B & 200/240 & -- & 120 & 100 & 140 & 120\\
C & 50 & 50 & 100 & 100 & -- & 100\\
\hline
\end{tabular}
\end{table}

\subsection{Video Fit}
\label{sec:video_fit}
One synchronised Vicon RGB camera (FLIR Blackfly S, 1616$\times$1240, 50\,Hz), at an oblique view $\sim$1.4\,m high, recorded each trial. Kinematics were reconstructed following Peiffer et al.\ \cite{peiffer_portable_2026,cotton_optimizing_2023,cotton_differentiable_2025}: 87 2D/3D MeTRAbs keypoints per undistorted frame \cite{sarandi_metrabs_2021} were fitted by gradient descent to a 40-DoF MuJoCo model (pelvis pose plus 34 joint angles), optimising trajectories, body scales and keypoint offsets per video using the intrinsics of the calibrated Vicon camera.

\subsection{Physics-Based Imitation Policies}
Fitted trajectories were tracked without retraining or EMG by two pretrained KinTwin policies \cite{cotton_kintwin_2025}: a torque policy and a 92-muscle policy trained via proximal policy optimisation with a penalised residual pelvis force. Clips were simulated at 30\,Hz once (torque) or five times (muscle). Runs completing $\ge$90\,\% of the clip were kept, dropping strides with residual force $>$20\,\% body weight for $>$20\,\% of the stride. For the EMG change analysis, failed muscle-policy clips were re-run on smoothed trajectories (zero-phase, second-order low-pass filtered; 6\,Hz cutoff).

\subsection{Outcome Measures}
For waveform and angle analyses, strides were paired at Vicon heel strikes (swing from Vicon toe-off; flexion/dorsiflexion positive), kept if 0.5--3.0\,s with $\ge$90\,\% valid samples, and time-normalised (0--100\,\%). Sagittal hip, knee and ankle stride-mean curves were compared by RMSE after removing each session-leg zero offset and by correlation $r$ (policies evaluated on videos completed by both). To capture gait deficits characteristic of HSP, i.e., prolonged stance and stride times, slower short-stepped walking, stiff-knee swing, reduced swing dorsiflexion and plantarflexed foot strike \cite{klebe_gait_2004,regensburger_inertial_2022,faccioli_gait_2023,lassmann_quantifying_2024}, we extracted four spatiotemporal parameters (stance duration, stride time, walking speed and step length) and three joint-angle parameters (peak swing knee flexion, peak swing ankle dorsiflexion and initial-contact ankle angle). Angle parameters were trial means over paired strides; stride time and stance duration were trial medians from each system's own gait events \cite{zeni_two_2008}, speed was 3D pelvis progression slope, and step length was inter-heel progression at heel strike (spatiotemporal parameters compared per trial by Bland-Altman limits of agreement, LoA, and ICC(A,1)). Post-treatment change was the post- minus pre-injection trial mean per cycle and leg (per cycle for speed), detectable if its Welch 95\,\% confidence interval (CI) excluded zero. Minimal detectable change was $\mathrm{MDC}=1.96\sqrt{2}\,\mathrm{SEM}$ for one trial ($1.96\sqrt{2/n}\,\mathrm{SEM}$ for $n$-trial means) from pooled within-session variance. Changes were evaluated by sign agreement and co-detection on reference-detectable units (Clopper-Pearson 95\,\% CIs), zero-intercept slope (gain), and LoA. Tracking criteria required sign agreement $\ge$75\,\% over $\ge$5 detectable changes (lower CI $>$50\,\%), gain 0.5--1.5, bias within $\pm$2\textdegree{}, 0.05\,s, 0.1\,m/s or 0.05\,m, and video MDC $\le$2$\times$ reference MDC.

EMG envelopes and summed per-muscle policy activations were normalised to each session's 95th walking-stride percentile to compare shape ($r$) and circular cross-correlation lag (policy minus EMG). Post-injection shift was the circular centre-of-activity change with stance and swing normalised separately (stance 0--60\,\%; swing 60--100\,\%) so that a longer stance does not move the bursts tied to toe-off. Each post-injection change was evaluated on treatment-cycle $\times$ leg $\times$ muscle units with $\ge$8 strides across $\ge$3 trials per session via sign agreement, gain, and zero-change skill $1 - \sum(\Delta_{\text{policy}}-\Delta_{\text{EMG}})^2 / \sum \Delta_{\text{EMG}}^2$ (cycle-bootstrap 95\,\% CIs). Given non-independent legs and Person A's repeated cycles, we add person-level, leave-one-out, inter-cycle and offset analyses.

\begin{figure*}[!t]
\centering
\includegraphics[width=0.95\textwidth]{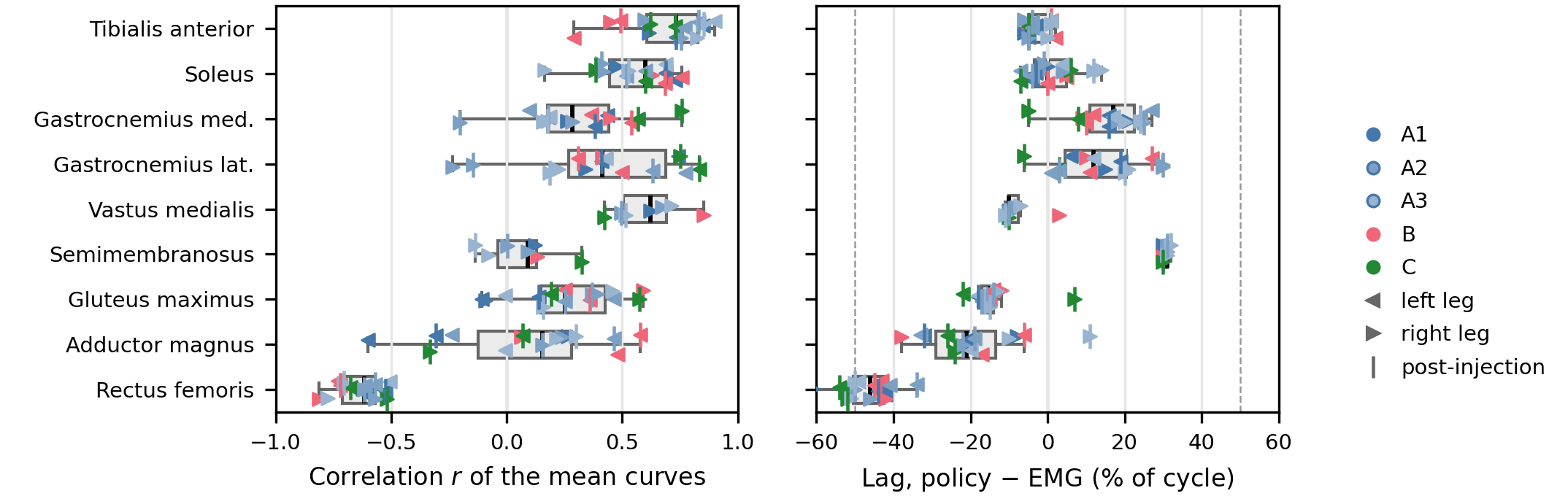}
\vspace{-1ex}
\caption{Agreement of the muscle-policy activation with the EMG envelope during walking. Left: correlation $r$ of the stride-mean curves. Right: cross-correlation lag (policy -- EMG; positive = policy later; dashed: $\pm$50\,\%, opposite phase). One point per treatment cycle, session and leg with at least 8 strides (colour = person, lighter = later cycle; triangle = leg; ``\textbar'' = post-injection session); boxes: median and quartiles.}
\label{fig:emg_overall}
\vspace{-1ex}
\end{figure*}

\section{Results}
\label{sec:results}

\subsection{Agreement of Joint Angles}
In the session of Fig.~\ref{fig:unified} (left), the video fit followed marker IK closely ($r$ = 0.99, 0.98 and 0.89 at hip, knee and ankle; offset-removed RMSE 2.7\textdegree{}, 3.5\textdegree{} and 2.9\textdegree{}). Across the five cycles (median over sessions and legs), RMSE was 2.7 [2.1--5.6]\textdegree{} at the hip, 3.5 [2.3--6.8]\textdegree{} at the knee and 3.8 [3.0--4.2]\textdegree{} at the ankle (median $r$ = 0.99, 0.97 and 0.78; Fig.~\ref{fig:rmse}), largest in person C at hip and knee. The fit underestimated marker-IK range of motion at hip and knee in all five cycles and at the ankle in four.

\subsection{Change After Botulinum Toxin}
\label{sec:results_change}
Per trial, video agreed closely with markers on walking speed, stride time and stance duration (ICC(A,1) = 0.91, 0.88 and 0.82; LoA $-$0.06 to 0.08\,m/s, $-$0.07 to 0.06\,s and $-$0.06 to 0.06\,s) and moderately on step length (ICC = 0.55; LoA $-$0.09 to 0.05\,m). Post-treatment, markers showed faster walking with shorter strides and stance in all three cycles of person A (speed $+$0.05 to $+$0.21\,m/s; stride time $-$0.04 to $-$0.13\,s; stance $-$0.02 to $-$0.09\,s), slower walking with longer strides and stance in C ($-$0.06\,m/s; $+$0.11 to $+$0.12\,s; $+$0.09 to $+$0.12\,s), and slightly longer stance ($+$0.04 to $+$0.07\,s) with minimal speed change in B (Fig.~\ref{fig:prepost}). Across the 35 spatiotemporal units, markers detected 27 changes; video matched the sign in 26 (96\,\%) and detected 25 (93\,\%), with speed changes within 0.03\,m/s of the reference and comparable one-trial MDCs (video vs.\ reference: stance duration 0.09 vs.\ 0.08\,s, stride time 0.12 vs.\ 0.12\,s, speed 0.16 vs.\ 0.12\,m/s, step length 0.05 vs.\ 0.05\,m). Both stance duration (9 of 9 detectable changes same sign, 95\,\% CI 66--100\,\%; gain 0.83) and stride time (8 of 8, 95\,\% CI 63--100\,\%; gain 0.97) met all tracking criteria, whereas speed (4 of 4; gain 1.06) and step length (5 of 6; gain 0.90) had lower CIs below 50\,\% (40\,\% and 36\,\%) due to small sample counts.

Across the 30 joint-angle units, changes were small (reference SD 3.0--3.2\textdegree{}; only 3 of 30 exceeded the 3.1--5.7\textdegree{} MDC). Of 26 detectable changes, video matched the sign in 17 (65\,\%, 95\,\% CI 44--83\,\%) and detected 13 (50\,\%): 5 of 7 for peak swing ankle dorsiflexion (3 detected), 6 of 9 for initial-contact ankle angle (4 detected) and 6 of 10 for peak swing knee flexion (6 detected). Video attenuated reference changes (gain $-$0.1 to 0.4) with small bias ($-$0.3 to 0.5\textdegree{}) but wide LoA (13--16\textdegree{}) and no angle parameter met the tracking criteria.

\subsection{Between People and Across Cycles}
\label{sec:results_person}
To check whether one participant drove the results, we stratified by person. Video-fit RMSE was similar across participants at the ankle (3.0--3.9\textdegree{}), largest in C at hip and knee, and spanned 1.9--5.2\textdegree{} across cycles, sessions and legs of A. The ankle zero offset was participant-specific (median $-$3.6\textdegree{}, $-$8.8\textdegree{} and $-$3.2\textdegree{} in A, B and C) but shifted between pre- and post-injection sessions by 1.9--3.8\textdegree{} (SD), comparable to the treatment changes.

Of 27 marker-detected spatiotemporal changes, 19 were in A and 3 and 5 in B and C; video detected 17, 3 and 5, plus four changes not significant in markers (two in B, one each in A2 and C). Sign agreement on detectable angle changes spanned 50--83\,\% across participants (10 of 16 in A, 5 of 6 in B, 2 of 4 in C; 60--70\,\% leaving any person out). Across A's three cycles, all four spatiotemporal parameters changed in the same direction every time in markers (7 of 7 units per cycle pair), and marker angle changes also correlated across pairs (A1--A2, A1--A3 and A2--A3: $r$ = 0.83, 0.57 and 0.59), whereas video angle changes repeated only between A1 and A2 ($r$ = 0.75 vs.\ $-$0.03 and $-$0.38 with A3, where video gain dropped from 0.29--0.56 to 0.08).

\subsection{Physics-Based Policies}
\label{sec:results_policies}
Across all 234 fitted videos, the torque policy completed 233 within 1.1--1.7\textdegree{} of the fit (Fig.~\ref{fig:unified}, middle). The muscle policy completed 847 of 1170 runs (170 of 234 videos; on the other 64, every run fell early), tracked less closely (2.7--9.3\textdegree{} RMSE, largest at the ankle) and needed larger residual forces ($>$20\,\% body weight for a median 14--31\,\% of the first 5\,s vs.\ 0--0.5\,\%). Against marker IK, the torque policy matched the fit within 0.5\textdegree{}, whereas the muscle policy had higher knee (1.5--2.8\textdegree{}) and ankle (up to 1.4\textdegree{}) error and lower hip error (0.3--1.5\textdegree{}), each in four cycles (Fig.~\ref{fig:rmse}). Torques were unvalidated without force plates.

Within sessions, muscle-policy activations matched EMG shape and timing (Fig.~\ref{fig:unified}, right, and Fig.~\ref{fig:emg_overall}) for tibialis anterior (median $r$ = 0.73, 0.45--0.85; lag $-$4\,\% of cycle), vastus medialis (0.61, 0.42--0.85; $-$9\,\%) and soleus (0.53, 0.47--0.69; 0\,\%); gastrocnemii matched burst shape ($r$ = 0.78 at lag) but lagged by 15--16\,\%, rectus femoris was out of phase ($r$ = $-$0.73 to $-$0.59), and other hip muscles correlated weakly (median $r$ = 0.12--0.36). Post-injection (46 cycle $\times$ leg $\times$ muscle units across four cycles; C and two right legs had $<$8 usable strides), 23 EMG centre-of-activity shifts were detectable; the policy matched the sign in 17 (74\,\%, 95\,\% CI 52--90\,\%; gain 0.29; unfiltered only: 12 of 17), but across all 46 units was no closer to EMG shifts than zero change (skill 0.09, 95\,\% CI $-$0.29 to 0.28). Reference filtering shifted centres of activity by $-$0.3 to 0.9\,\% (median), yet 50--71\,\% of A2 and A3 post-injection strides needed filtering. Overall, the muscle policy did not capture post-injection EMG shifts.

\section{Discussion}
\label{sec:discussion}

For longitudinal monitoring, the critical question is whether a system resolves change across visits, not merely single-visit waveforms. Across five treatment cycles comparing pre- to post-injection gait, monocular video captured post-botulinum-toxin changes in walking speed, stride time, step length and stance duration with MDCs comparable to markers across all three participants; both stride time and stance duration met every tracking criterion. These spatiotemporal outcomes, previously obtained in HSP with wearable inertial sensors \cite{regensburger_inertial_2022,loris_mobile_2023,ibrahim_mobile_2024}, can thus be measured in clinics with one camera and nothing on the body. Conversely, joint-angle changes were mostly smaller than single-trial marker variability; where markers detected a change, video matched its sign in about two-thirds of units (50--83\,\% per person; 60--70\,\% leaving any person out), with confidence bounds reaching chance. Crucially, bilateral calf injections targeted the ankle, which accounted for 16 of the 26 detectable angle changes, yet the ankle is the hardest joint for monocular video to track (3.8\textdegree{} RMSE, $r$ = 0.78; Fig.~\ref{fig:rmse}) \cite{stenum_two-dimensional_2021,peiffer_portable_2026}. Accordingly, video co-detected only 7 of 16 ankle changes (3 of 7 swing dorsiflexion, 4 of 9 initial contact; gain $-$0.10 and 0.14) versus 6 of 10 at the knee (gain 0.38). More generally, $\sim$3\textdegree{} changes are masked by 2.7--3.8\textdegree{} RMSEs, aligning with reviews judging markerless angles insufficient for subtle clinical changes \cite{wade_applications_2022}; resolving them needs larger effects or multi-trial averaging (19-trial reference MDC: 0.7--1.3\textdegree{}). Moreover, markers are imperfect across visits: re-application altered inter-marker segment lengths by up to 5\,cm, the video--marker zero offset shifted by 1.9--3.8\textdegree{} (SD) within cycles, and session-specific skeleton calibration shifted reference angle changes by a median 2.4\textdegree{} (sign agreement 61\,\% vs.\ 65\,\%), consistent with upper-limb evidence attributing session-to-session bias shifts largely to marker-placement error rather than markerless tracking \cite{unger_differentiable_2026}.

Driving pretrained imitation policies from video fits yielded torques and muscle activations without extra sensors, but did not improve kinematics: the torque policy reproduced the fit, while the muscle policy tracked knees and ankles less closely, matching KinTwin's benchmarks \cite{cotton_kintwin_2025}. Unlike policies conditioned on noisy video keypoints and trained with marker rewards to denoise monocular estimates \cite{smyrnakis_advancing_2024}, KinTwin tracks fitted joint trajectories directly and thus inherits upstream pose errors. Within sessions, activations correlated with EMG for uniarticular muscles at well-tracked joints (tibialis anterior, soleus, vastus medialis), but failed for biarticular rectus femoris and redundant hip muscles. Moreover, gastrocnemius lagged by a sixth of the cycle, far beyond electromechanical delay, suggesting $r$ = 0.53--0.73 largely reflects nominal gait-phase timing, as kinematics alone cannot identify which pathological firing pattern drives a movement. Post-injection, the policy matched the sign in about three-quarters of detectable EMG shifts yet had near-zero skill overall, compounded by fallback filtering on unstable clips, underscoring the need for EMG-informed training \cite{cotton_kintwin_2025}.

Limitations include five cycles across three people, post-injection visits at 8--19 days (reflecting early neuromuscular change rather than 2-month functional peak \cite{faccioli_gait_2023}), one laboratory, and no concurrent Spastic Paraplegia Rating Scale change. Intervals across leg and cycle units are optimistic given bilateral injections and repeated cycles in Person A. Finally, we studied sagittal kinematics during straight walking on a clear walkway with an intrinsically calibrated oblique camera. Larger cohorts, longer follow-up, EMG-informed policies, and tests with uncalibrated handheld smartphones are needed before moving from clinic visits to home monitoring.

\section{Conclusion}
\label{sec:conclusion}

Across five botulinum toxin treatment cycles in three people with HSP, a biomechanical model fitted to single-camera video captured post-treatment changes in walking speed, stride time, step length and stance duration with sensitivity comparable to marker-based capture, whereas few-degree sagittal knee and ankle angle changes fell within session-to-session error. Pretrained imitation policies driven by video fits estimated torques and distal-muscle phase activity without improving joint angles or resolving post-injection EMG shifts. Single-camera video can already complement gait laboratories by following spatiotemporal parameters at routine HSP clinic visits, while joint-angle and neuromuscular monitoring require larger cohorts, multi-trial averaging, EMG-informed policies, and tests with uncalibrated smartphones.

\bibliographystyle{IEEEtran} %
\bibliography{IEEEabrv,references.bib}

\begin{thebibliography}{10}
\providecommand{\url}[1]{#1}
\csname url@samestyle\endcsname
\providecommand{\newblock}{\relax}
\providecommand{\bibinfo}[2]{#2}
\providecommand{\BIBentrySTDinterwordspacing}{\spaceskip=0pt\relax}
\providecommand{\BIBentryALTinterwordstretchfactor}{4}
\providecommand{\BIBentryALTinterwordspacing}{\spaceskip=\fontdimen2\font plus
\BIBentryALTinterwordstretchfactor\fontdimen3\font minus \fontdimen4\font\relax}
\providecommand{\BIBforeignlanguage}[2]{{%
\expandafter\ifx\csname l@#1\endcsname\relax
\typeout{** WARNING: IEEEtran.bst: No hyphenation pattern has been}%
\typeout{** loaded for the language `#1'. Using the pattern for}%
\typeout{** the default language instead.}%
\else
\language=\csname l@#1\endcsname
\fi
#2}}
\providecommand{\BIBdecl}{\relax}
\BIBdecl

\bibitem{shribman_hereditary_2019}
S.~Shribman \emph{et~al.}, ``Hereditary spastic paraplegia: from diagnosis to emerging therapeutic approaches,'' \emph{Lancet Neurol.}, vol.~18, no.~12, pp. 1136--1146, 2019.

\bibitem{loris_mobile_2023}
E.~Loris \emph{et~al.}, ``Mobile digital gait analysis objectively measures progression in hereditary spastic paraplegia,'' \emph{Ann. Clin. Transl. Neurol.}, vol.~10, no.~3, pp. 447--452, 2023.

\bibitem{siow_outcome_2023}
S.-F. Siow \emph{et~al.}, ``Outcome {Measures} and {Biomarkers} for {Clinical} {Trials} in {Hereditary} {Spastic} {Paraplegia}: {A} {Scoping} {Review},'' \emph{Genes}, vol.~14, no.~9, p. 1756, 2023.

\bibitem{schule_spastic_2006}
R.~Schüle \emph{et~al.}, ``The {Spastic} {Paraplegia} {Rating} {Scale} ({SPRS}): a reliable and valid measure of disease severity,'' \emph{Neurology}, vol.~67, no.~3, pp. 430--434, 2006.

\bibitem{klebe_gait_2004}
S.~Klebe \emph{et~al.}, ``Gait analysis of sporadic and hereditary spastic paraplegia,'' \emph{J. Neurol.}, vol. 251, no.~5, pp. 571--578, 2004.

\bibitem{lassmann_quantifying_2024}
C.~Lassmann \emph{et~al.}, ``Quantifying the {Restoration} of a {Norm}-{Like} {Gait} {Pattern} from {Mid}-{Foot} {Strike} by {Botulinum}-{Toxin}-{A} {Treatment} in a {Patient} with {Hereditary} {Spastic} {Paraplegia},'' in \emph{Converging Clin. Eng. Res. Neurorehabil. V ({ICNR})}, 2024, pp. 406--410.

\bibitem{regensburger_inertial_2022}
M.~Regensburger \emph{et~al.}, ``Inertial {Gait} {Sensors} to {Measure} {Mobility} and {Functioning} in {Hereditary} {Spastic} {Paraplegia}: {A} {Cross}-sectional {Multicenter} {Clinical} {Study},'' \emph{Neurology}, vol.~99, no.~10, pp. e1079--e1089, 2022.

\bibitem{ibrahim_mobile_2024}
A.~A. Ibrahim \emph{et~al.}, ``Mobile digital gait analysis captures effects of botulinum toxin in hereditary spastic paraplegia,'' \emph{Eur. J. Neurol.}, vol.~31, no.~8, p. e16367, 2024.

\bibitem{stenum_two-dimensional_2021}
J.~Stenum, C.~Rossi, and R.~T. Roemmich, ``Two-dimensional video-based analysis of human gait using pose estimation,'' \emph{PLOS Comput. Biol.}, vol.~17, no.~4, p. e1008935, 2021.

\bibitem{cotton_transforming_2022}
R.~J. Cotton \emph{et~al.}, ``Transforming {Gait}: {Video}-{Based} {Spatiotemporal} {Gait} {Analysis},'' in \emph{Proc. Annu. Int. Conf. {IEEE} Eng. Med. Biol. Soc. ({EMBC})}, 2022, pp. 115--120.

\bibitem{stenum_clinical_2024}
J.~Stenum \emph{et~al.}, ``Clinical gait analysis using video-based pose estimation: Multiple perspectives, clinical populations, and measuring change,'' \emph{PLOS Digit. Health}, vol.~3, no.~3, p. e0000467, 2024.

\bibitem{wade_applications_2022}
L.~Wade \emph{et~al.}, ``Applications and limitations of current markerless motion capture methods for clinical gait biomechanics,'' \emph{PeerJ}, vol.~10, p. e12995, 2022.

\bibitem{horsak_concurrent_2023}
B.~Horsak \emph{et~al.}, ``Concurrent validity of smartphone-based markerless motion capturing to quantify lower-limb joint kinematics in healthy and pathological gait,'' \emph{J. Biomech.}, vol. 159, p. 111801, 2023.

\bibitem{horsak_validity_2025}
B.~Horsak \emph{et~al.}, ``Validity and reliability of monocular {3D} markerless gait analysis in simulated pathological gait: {A} comparative study with {OpenCap},'' \emph{J. Biomech.}, vol. 193, p. 112986, 2025.

\bibitem{cotton_optimizing_2023}
R.~J. Cotton \emph{et~al.}, ``Optimizing {Trajectories} and {Inverse} {Kinematics} for {Biomechanical} {Analysis} of {Markerless} {Motion} {Capture} {Data},'' in \emph{Proc. {IEEE} Int. Conf. Rehabil. Robot. ({ICORR})}, 2023, pp. 1--6.

\bibitem{peiffer_portable_2026}
J.~D. Peiffer \emph{et~al.}, ``Portable biomechanics laboratory enables clinically accessible movement analysis from a handheld smartphone,'' \emph{npj Digit. Med.}, vol.~9, no.~1, p. 692, 2026.

\bibitem{molteni_comparing_2025}
L.~E. Molteni and G.~Andreoni, ``\BIBforeignlanguage{en}{Comparing the {Accuracy} of {Markerless} {Motion} {Analysis} and {Optoelectronic} {System} for {Measuring} {Gait} {Kinematics} of {Lower} {Limb}},'' \emph{\BIBforeignlanguage{en}{Bioengineering}}, vol.~12, no.~4, p. 424, Apr. 2025.

\bibitem{cotton_kintwin_2025}
R.~J. Cotton, ``{KinTwin}: Imitation learning with torque and muscle driven biomechanical models enables precise replication of able-bodied and impaired movement from markerless motion capture,'' arXiv:2505.13436, 2025.

\bibitem{simos_kinesis_2025}
M.~Simos, A.~S. Chiappa, and A.~Mathis, ``{KINESIS}: Motion imitation for human musculoskeletal locomotion,'' in \emph{Proc. {IEEE} Int. Conf. Robot. Autom. ({ICRA})}, 2026, pp. 20\,907--20\,914.

\bibitem{hermens_development_2000}
H.~J. Hermens \emph{et~al.}, ``Development of recommendations for {SEMG} sensors and sensor placement procedures,'' \emph{J. Electromyogr. Kinesiol.}, vol.~10, no.~5, pp. 361--374, 2000.

\bibitem{zeni_two_2008}
J.~A. Zeni, J.~G. Richards, and J.~S. Higginson, ``Two simple methods for determining gait events during treadmill and overground walking using kinematic data,'' \emph{Gait \& Posture}, vol.~27, no.~4, pp. 710--714, 2008.

\bibitem{cotton_differentiable_2025}
R.~J. Cotton, ``Differentiable {Biomechanics} {Unlocks} {Opportunities} for {Markerless} {Motion} {Capture},'' in \emph{Proc. {IEEE} Int. Conf. Rehabil. Robot. ({ICORR})}, 2025, pp. 44--51.

\bibitem{sarandi_metrabs_2021}
I.~Sárándi \emph{et~al.}, ``{MeTRAbs}: {Metric}-{Scale} {Truncation}-{Robust} {Heatmaps} for {Absolute} {3D} {Human} {Pose} {Estimation},'' \emph{IEEE Trans. Biom. Behav. Identity Sci.}, vol.~3, no.~1, pp. 16--30, 2021.

\bibitem{faccioli_gait_2023}
S.~Faccioli \emph{et~al.}, ``Gait analysis patterns and rehabilitative interventions to improve gait in persons with hereditary spastic paraplegia: a systematic review and meta-analysis,'' \emph{Front. Neurol.}, vol.~14, p. 1256392, 2023.

\bibitem{unger_differentiable_2026}
T.~Unger \emph{et~al.}, ``Differentiable biomechanics for markerless motion capture in upper limb stroke rehabilitation: A comparison with optical motion capture,'' \emph{IEEE Trans. Med. Robot. Bionics}, vol.~8, no.~1, pp. 90--97, 2026.

\bibitem{smyrnakis_advancing_2024}
N.~Smyrnakis, T.~Karakostas, and R.~J. Cotton, ``Advancing monocular video-based gait analysis using motion imitation with physics-based simulation,'' in \emph{Proc. {IEEE} {RAS/EMBS} Int. Conf. Biomed. Robot. Biomechatron. ({BioRob})}, 2024, pp. 102--108.

\end{thebibliography}

\end{document}